\documentclass{article}

\usepackage[preprint]{neurips_2024}

\usepackage[utf8]{inputenc} 
\usepackage[T1]{fontenc}    
\usepackage{hyperref}       
\usepackage{url}            
\usepackage{booktabs}       
\usepackage{amsfonts}       
\usepackage{nicefrac}       
\usepackage{microtype}      
\usepackage{xcolor}         
\usepackage{amsmath}
\usepackage{graphicx}       
\usepackage{enumitem}
\usepackage{pifont}
\usepackage{amssymb}
\usepackage{multirow}
\usepackage{placeins}

\title{VOX: Language Models Speak in Waveforms}

\author{%
    \textbf{Albert Du$^{*}$} \\
    Independent Researcher
    \And
    \textbf{Yanqing Liu} \\
    Microsoft
}

\begin{document}

\maketitle
\def\thefootnote{*}\footnotetext[1]{Corresponding author: Albert Du, parakpurple@gmail.com}\def\thefootnote{\arabic{footnote}}

\begin{abstract}
Across generative modalities, a foundational question is re-emerging: \emph{must generative models rely on lossy intermediate tokenizers and separate decoders, or can they operate directly in raw signal space?} In computer vision, pixel-space generative models such as JiT and PixelDiT have shown that direct $x$-prediction over large patches paired with hierarchical refinement eliminates VAEs without sacrificing fidelity. In speech synthesis, however, zero-shot text-to-speech (TTS) still overwhelmingly depends on discrete neural codecs, continuous codec latents, or mel-spectrograms paired with external decoders/vocoders, while first-generation raw-waveform TTS models---such as WavTTS (160-sample patches at 16\,kHz) and BareWave (768-sample patches at 24\,kHz)---rely on non-autoregressive (NAR) Diffusion Transformers trained from scratch that require fixed duration estimates, lack KV-caching, and are structurally incompatible with the causal autoregressive paradigm required for joint multimodal training alongside text and other modalities in unified LLMs. We present \textbf{VOX}, a single-stage framework that enables a pretrained text LLM (Qwen3-4B) to \emph{speak directly in raw 24\,kHz waveforms at an unprecedented 1,024-sample patch scale (24\,Hz)}---with no discrete audio vocabulary, no external duration predictor, and no standalone vocoder. VOX unifies inter-chunk causal autoregression (with KV-cache across 2-second chunks and dynamic stopping) with intra-chunk bidirectional $x$-prediction flow matching. To overcome the \emph{Three Walls} of large-patch raw-waveform LMs---the semantic--phase gap, frequency--resolution bottleneck, and speaker--context entanglement---VOX introduces a unified \textbf{time--frequency decoupling} design: (1) along the \emph{frequency axis}, a dual-resolution raw-waveform hierarchy (24\,Hz Semantic Backbone $\rightarrow$ 96\,Hz Harmonic Refiner) separates semantic planning from fine-grained harmonic and high-frequency synthesis; and (2) along the \emph{flow-time axis}, Acoustic Grounding with early-time WavLM Representation Alignment anchors phonetic formation, while late-time speaker supervision and decoupled speaker conditioning preserve speaker identity without compromising intelligibility or acoustic fidelity. Trained on 100K hours of Emilia speech, VOX achieves \textbf{2.59\% WER}, \textbf{0.66 SIM-O}, and \textbf{3.89 UTMOS} at its default 32-NFE setting on the \texttt{Seed-TTS-Eval} (EN) benchmark directly in 24\,kHz raw waveform space, establishing the first \textbf{AR Waveform Space} benchmark.
\end{abstract}

\begin{figure}[!htbp]
\centering
\includegraphics[width=1.0\textwidth]{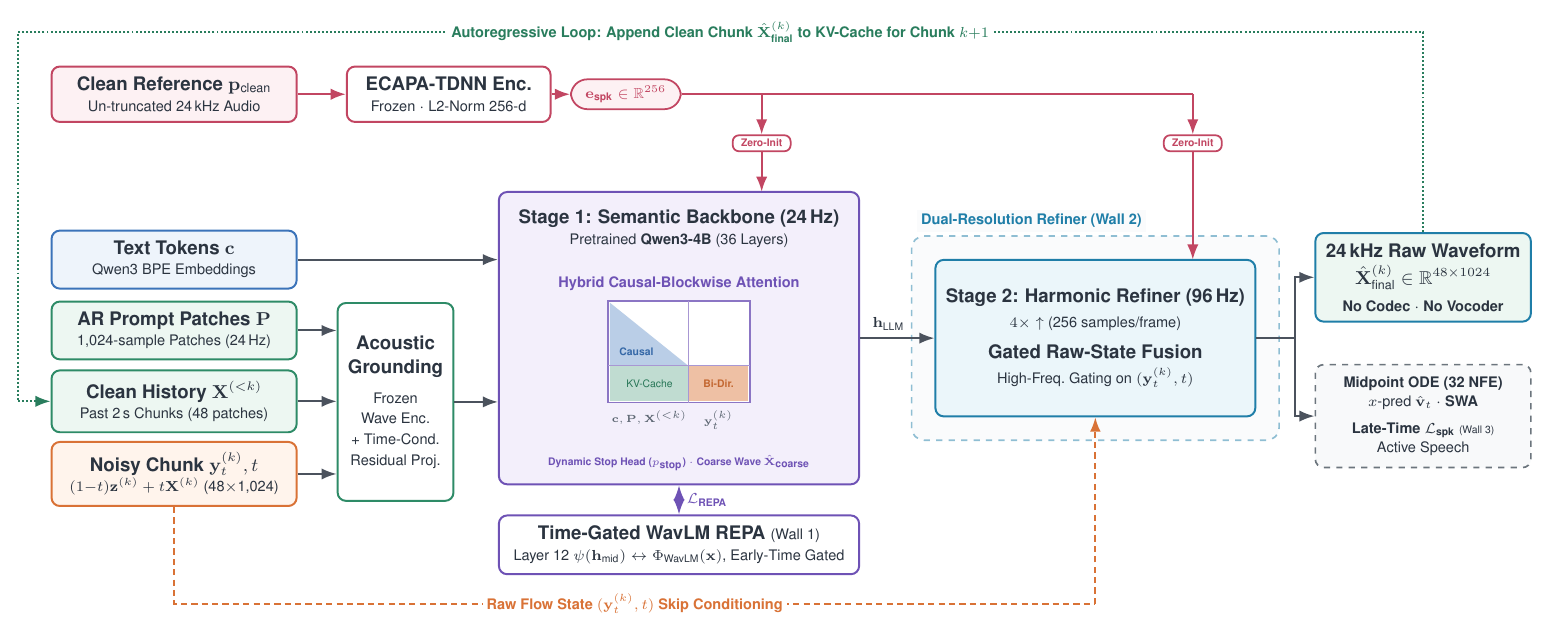}
\caption{Overview of \textbf{VOX}. A pretrained text LLM (Qwen3-4B) processes text tokens, a raw-waveform speaker prompt, and clean historical chunks causally (with KV-cache), while predicting each 2-second raw waveform chunk (48 patches $\times$ 1,024 samples at 24\,kHz) via intra-chunk bidirectional $x$-prediction flow matching, anchored by Acoustic Grounding and time-gated WavLM REPA (Wall~1). Coarse 24\,Hz representations are progressively refined in raw waveform coordinates through a 96\,Hz Harmonic Refiner (Wall~2), conditioned across both stages via zero-initialized projections of a decoupled 256-d ECAPA-TDNN speaker embedding and supervised with a late-time speaker objective (Wall~3).}
\label{fig:overview}
\end{figure}

\section{Introduction}
\label{sec:intro}

For nearly a decade, high-dimensional generative modeling has been governed by a two-stage orthodoxy: compress raw signals into a lower-dimensional latent or discrete token space via a pretrained autoencoder, model that compressed space with a Transformer or diffusion backbone, and reconstruct the final output with a separate decoder. Recently, however, computer vision has witnessed a decisive \emph{return to raw signal space}. Pixel-space generative models such as JiT~\citep{li2025jit} and PixelDiT~\citep{yu2025pixeldit} have demonstrated that directly predicting clean pixel patches ($x$-prediction) via large-patch and hierarchical Transformers eliminates VAEs entirely while rivaling or surpassing latent diffusion models on ImageNet and text-to-image benchmarks.

In speech synthesis, the analogous transition is both more urgent and fundamentally harder. Modern zero-shot text-to-speech (TTS) systems remain overwhelmingly tethered to two-stage pipelines: discrete neural codec language models~\citep{wang2023neural,anastassiou2024seedtts,du2024cosyvoice} suffer from quantization bottlenecks and multi-codebook sequence inflation~\citep{copet2023simple,li2024investigating}, while continuous mel-spectrogram or latent flow-matching systems~\citep{eskimez2024e2,chen2024f5,meng2024autoregressive,wang2025streammel} still rely on separately trained neural vocoders whose reconstruction artifacts cannot be corrected end-to-end. Very recently, pioneering raw-waveform audio models---including WavFlow~\citep{zhou2026wavflow}, WavTTS~\citep{chen2026wavtts}, and BareWave~\citep{fan2026barewave}---have taken the first step toward eliminating vocoders by applying non-autoregressive (NAR) Diffusion Transformers (DiTs) directly to patched waveforms.

Yet these first-generation raw-waveform TTS models still face three key limitations:
\begin{itemize}[leftmargin=1.5em]
\item \textbf{Architectural incompatibility with unified multimodal LLMs.} Because full-utterance bidirectional NAR DiTs operate over fixed-length sequences without causal autoregression, they cannot be natively interleaved or jointly trained alongside text and other modalities within a unified decoder-only LLM backbone~\citep{xu2025qwen3}---confining them to standalone, task-specific speech engines rather than native tokenizer-free speech modules for Omni-LLMs.
\item \textbf{Non-autoregressive rigidity and quadratic full-utterance scaling.} NAR flow matching operates over the full utterance simultaneously, requiring upfront total duration estimation---which can constrain natural prosody, pacing, and pause placement when the estimated length is suboptimal---while preventing causal KV-caching and precluding open-ended or streaming generation. Moreover, full-utterance bidirectional attention over fine-grained patches incurs $O(L^2)$ compute and memory overhead on every ODE step, degrading efficiency as utterance length grows.
\item \textbf{Patch-scale, single-resolution, and spectral-supervision bottlenecks.} Prior raw-waveform TTS models operate at smaller patch sizes---160 samples at 16\,kHz (100\,Hz) in WavTTS~\citep{chen2026wavtts} and 768 samples at 24\,kHz (31.25\,Hz) in BareWave~\citep{fan2026barewave}---and rely on a single flat Transformer resolution, compensating with heavy un-gated multi-scale mel losses across all $t$ or complex two-stage continuation schedules. Pushing to compact, LLM-friendly \textbf{1,024-sample patches at 24\,kHz} (24\,Hz token rate---$4.17\times$ lower frame rate and $6.4\times$ larger patch dimension than WavTTS) forces a flat model to simultaneously capture long-range semantics and fine-grained high-frequency harmonic phase, causing muffled fricatives, blurred transients, and patch-boundary artifacts.
\end{itemize}

In this work, we ask: \emph{Can a pretrained text language model speak directly in raw 24\,kHz waveforms at a compact 1,024-sample patch granularity---autoregressively, with dynamic duration, KV-caching, and zero vocoder---while matching modern zero-shot TTS benchmarks?}

We answer this affirmatively with \textbf{VOX} (\emph{Language Models Speak in Waveforms}; Figure~\ref{fig:overview}). Building directly upon the \emph{Next Tokens Denoising} (Dragon-FM) paradigm~\citep{liu2025dragonfm}---which unified inter-chunk causal autoregression with intra-chunk parallel flow matching over compact 12.5\,Hz FSQ codec chunks---and inspired by the large-patch manifold $x$-prediction insight of pixel-space generative models~\citep{li2025jit} and hierarchical refinement~\citep{yu2025pixeldit}, VOX eliminates the neural codec and vocoder altogether and elevates chunk-wise autoregressive flow matching directly into \textbf{24\,kHz raw waveform space}. A pretrained 36-layer Qwen3-4B LLM~\citep{yang2025qwen3} processes text tokens, a raw-waveform speaker prompt, and clean historical chunks causally (with full KV-cache reuse and learned dynamic stopping), while predicting each 2-second waveform chunk (48 patches $\times$ 1,024 samples at 24,576\,Hz) in parallel via intra-chunk bidirectional $x$-prediction flow matching. Rather than forcing the 24\,Hz LLM to resolve every sample inside a 1,024-sample patch alone, VOX progressively refines its raw waveform prediction through a lightweight 96\,Hz Harmonic Refiner---trained end-to-end in raw waveform coordinates. Table~\ref{tab:paradigm} positions VOX against two-stage TTS systems, its direct predecessor Dragon-FM~\citep{liu2025dragonfm}, and contemporary raw-waveform DiTs.

\begin{table}[t]
\centering
\setlength{\tabcolsep}{4.5pt}
\renewcommand{\arraystretch}{1.25}
\resizebox{\textwidth}{!}{%
\begin{tabular}{lcccccc}
\toprule
\textbf{Model} & \textbf{Output Space} & \textbf{Wave Patch / SR} & \textbf{No Vocoder} & \textbf{AR + KV-Cache} & \textbf{Dynamic Len.} & \textbf{Multi-Res. Wave} \\
\midrule
VALL-E~\citep{wang2023neural} & Discrete RVQ & -- & \textcolor{red}{$\times$} & \textcolor{green}{\ding{51}} & \textcolor{green}{\ding{51}} & \textcolor{red}{$\times$} \\
E2 / F5-TTS~\citep{eskimez2024e2,chen2024f5} & Mel-Spectrogram & -- & \textcolor{red}{$\times$} & \textcolor{red}{$\times$} & \textcolor{red}{$\times$} & \textcolor{red}{$\times$} \\
DiTAR / ARDiT~\citep{jia2025ditar,liu2024autoregressive} & Continuous Latent & -- & \textcolor{red}{$\times$} & \textcolor{green}{\ding{51}} & \textcolor{green}{\ding{51}} & \textcolor{red}{$\times$} \\
Dragon-FM (NTD)~\citep{liu2025dragonfm} & FSQ Codec (12.5\,Hz) & -- & \textcolor{red}{$\times$} & \textcolor{green}{\ding{51}} & \textcolor{green}{\ding{51}} & \textcolor{red}{$\times$} \\
WavTTS~\citep{chen2026wavtts} & Raw Waveform & 160 / 16\,kHz & \textcolor{green}{\ding{51}} & \textcolor{red}{$\times$} & \textcolor{red}{$\times$} & \textcolor{red}{$\times$} \\
BareWave~\citep{fan2026barewave} & Raw Waveform & 768 / 24\,kHz & \textcolor{green}{\ding{51}} & \textcolor{red}{$\times$} & \textcolor{red}{$\times$} & \textcolor{red}{$\times$} \\
\textbf{VOX (Ours)} & \textbf{Raw Waveform} & \textbf{1,024 / 24\,kHz} & \textcolor{green}{\ding{51}} & \textcolor{green}{\ding{51}} & \textcolor{green}{\ding{51}} & \textcolor{green}{\ding{51}} \\
\bottomrule
\end{tabular}}
\vspace{6pt}
\caption{Paradigm comparison across two-stage TTS models, Dragon-FM (Next Tokens Denoising)~\citep{liu2025dragonfm}, contemporary raw-waveform NAR DiTs (WavTTS, BareWave), and VOX. Extending Dragon-FM's chunk-wise AR flow-matching paradigm directly to raw audio, VOX is the first framework to reach 1,024-sample large patching at 24\,kHz (24\,Hz token rate) within a causal autoregressive language model without any neural codec or vocoder.}
\label{tab:paradigm}
\end{table}

Our core contributions are threefold:
\begin{enumerate}[leftmargin=1.5em]
\item \textbf{Tokenizer-Free, Vocoder-Free Raw-Waveform Language Modeling at 1,024-Sample Scale.} We present \textbf{VOX}, the first framework to enable a pretrained text LLM (Qwen3-4B) to speak directly in raw 24\,kHz waveforms at a compact 24\,Hz token rate (1,024 samples/patch---$4.17\times$ lower frame rate than 16\,kHz WavTTS and $1.33\times$ coarser than 24\,kHz BareWave, substantially reducing inference sequence length, attention cost, and KV-cache footprint). By unifying inter-chunk causal autoregression with intra-chunk bidirectional $x$-prediction flow matching over \emph{lossless} waveform patches, VOX breaks the classic frame-rate--fidelity trade-off of lossy low-Hz codecs: with $N_{\text{NFE}}$ ODE function evaluations per 2\,s chunk (batched CFG), its effective decoding rate is $N_{\text{NFE}} / 2$ sequential LLM passes per second---\textbf{8 passes/sec at 16 NFE} (8-step Midpoint or 16-step Euler) and \textbf{16 passes/sec at 32 NFE} (our default 16-step second-order Midpoint solver, 2 NFE/step)---without discarding any acoustic information, while remaining flexibly tunable at inference time.
\item \textbf{Systematic Diagnosis and Time--Frequency Decoupled Architecture.} We identify the \emph{Three Walls} governing large-patch raw-waveform LMs---the semantic--phase gap, the frequency--resolution bottleneck, and the speaker--context entanglement---and resolve them via a unified time--frequency decoupling principle: along the \emph{frequency axis}, a 24\,Hz$\rightarrow$96\,Hz multi-resolution raw-waveform hierarchy separates semantic planning from fine-grained harmonic synthesis; along the \emph{flow-time axis}, Acoustic Grounding with early-time WavLM REPA anchors phonetic formation, while late-time speaker supervision and decoupled speaker conditioning lock in speaker identity without compromising intelligibility or acoustic fidelity.
\item \textbf{Empirical Laws and a New AR Raw-Waveform Benchmark.} Through controlled ablations on raw-waveform flow matching, we uncover the strict orthogonality between multi-resolution raw-waveform refinement and global speaker conditioning (lifting SIM-O from 0.56 to 0.65 while reducing WER from 3.52\% to 2.92\%), quantify critical raw-space ODE invariants (low-$t$ phonetic budget and decoupled clean-prompt embedding), and establish the first \textbf{AR Waveform Space} benchmark, achieving \textbf{2.59\% WER}, \textbf{0.66 SIM-O}, and \textbf{3.89 UTMOS} on full \texttt{Seed-TTS-Eval} (EN) and \textbf{3.09\% WER}, \textbf{0.648 SIM-O}, and \textbf{3.96 UTMOS} on \texttt{LibriSpeech-PC test-clean} at default 32 NFE directly in 24\,kHz waveform space.
\end{enumerate}

\section{Related Work}
\label{sec:related}

\paragraph{Pixel-Space Image and Video Generation.}
In visual generation, latent diffusion models~\citep{rombach2022high} long dominated image and video synthesis by delegating high-frequency reconstruction to a separately trained VAE. Recently, however, a decisive wave of pixel-space generative models has challenged this two-stage orthodoxy by operating end-to-end in raw pixel space. PixelFlow~\citep{chen2025pixelflow} eliminates VAEs through multi-scale cascade flow matching over raw pixels, progressively increasing spatial resolution across denoising stages. JiT~\citep{li2025jit} (\emph{Back to Basics}) establishes from the manifold hypothesis that directly predicting clean data ($x$-prediction) rather than noised quantities allows plain large-patch Transformers to scale cleanly without tokenizers. Pushing architectural decoupling further, DeCo~\citep{ma2025deco} introduces frequency-decoupled pixel diffusion, pairing a semantic DiT for low-frequency structure with a lightweight pixel decoder and frequency-aware flow-matching loss for high-frequency details; PixelDiT~\citep{yu2025pixeldit} adopts a dual-level Transformer combining a patch-level semantic DiT with a pixel-level refinement DiT; and PixelDiT2~\citep{yu2026pixeldit2} introduces representation grounding to explicitly guide pixel-space denoising with pretrained foundation features without introducing a latent bottleneck. Together, these visual breakthroughs---large-patch $x$-prediction, frequency/multi-resolution decoupling, and representation grounding---directly mirror and motivate the architectural principles behind VOX in raw audio waveforms.

\paragraph{Two-Stage Neural and Zero-Shot TTS.}
Neural speech synthesis evolved from early Transformer acoustic models and end-to-end latent/adversarial architectures---such as Transformer TTS~\citep{li2019neural}, FastSpeech~\citep{fastspeech}, VITS~\citep{kim2021conditional}, DelightfulTTS~\citep{liu2021delightfultts}, DelightfulTTS~2~\citep{liu2022delightfultts}, and NaturalSpeech~\citep{tan2024naturalspeech}---to large-scale zero-shot systems. Mainstream zero-shot TTS models divide into discrete/factorized neural codec models~\citep{defossez2022high,kumar2023dac}, including VALL-E~\citep{wang2023neural,han2024vall}, NaturalSpeech~3~\citep{ju2024naturalspeech}, FoundationTTS~\citep{xue2023foundationtts}, and TorToise-TTS~\citep{betker2023better}, and non-autoregressive continuous spectrogram/latent diffusion and flow-matching~\citep{lipman2022flow,liu2022flow} models such as NaturalSpeech~2~\citep{shen2023naturalspeech}, Voicebox~\citep{le2024voicebox}, E2~\citep{eskimez2024e2}, F5-TTS~\citep{chen2024f5}, and ImageTTS~\citep{pei2026imagetts} (which adapts a pretrained image DiT~\citep{peebles2023dit} over pseudo-RGB mel-spectrogram VAE latents). Despite strong benchmark fidelity, all of these two-stage pipelines remain constrained by lossy intermediate representations and separately trained neural vocoders~\citep{siuzdak2024vocos}.

\paragraph{Autoregressive Continuous and Chunk-Wise Flow Matching.}
To avoid discrete quantization artifacts while preserving causal generation and dynamic duration, recent works---inspired in part by continuous autoregressive modeling with diffusion loss in vision (MAR~\citep{li2024autoregressive})---explore autoregressive modeling over continuous acoustic tokens, including MELLE~\citep{meng2024autoregressive}, continuous speech token LLMs~\citep{yuan2024continuous}, StreamMel~\citep{wang2025streammel}, FELLE~\citep{wang2025felle}, ARDiT~\citep{liu2024autoregressive}, and DiTAR~\citep{jia2025ditar}. Most closely related to our generative formulation is \textbf{Next Tokens Denoising (Dragon-FM)}~\citep{liu2025dragonfm}, which introduced chunk-wise autoregressive flow matching for speech synthesis: by predicting 2-second blocks autoregressively across chunks (preserving causal KV-caching and dynamic length) while denoising tokens in parallel with bidirectional attention within each chunk, Dragon-FM bridged the efficiency gap between AR language models and flow matching. However, Dragon-FM still relies on a lossy, separately trained 12.5\,Hz FSQ neural codec and causal ISTFT decoder. VOX directly elevates chunk-wise AR flow matching into \emph{lossless} 24\,kHz raw waveform space on a pretrained Qwen3-4B LLM, eliminating both the codec and external decoder while introducing $t$-gated WavLM~\citep{chen2022wavlm} representation alignment (REPA)~\citep{yu2024repa} focused on early phonetic formation.

\paragraph{Raw-Waveform Audio and Speech Synthesis.}
Direct raw-waveform speech modeling traces back to autoregressive sample-level synthesis (WaveNet~\citep{oord2016wavenet}), spectrogram-free TTS (Wave-Tacotron~\citep{weiss2021wavetacotron}), and waveform-space diffusion (DiffWave~\citep{kong2021diffwave}). Motivated by the same desire to eliminate lossy compression and vocoder mismatch at modern zero-shot scale, direct raw-waveform flow matching has recently re-emerged in audio. WavFlow~\citep{zhou2026wavflow} explores general audio generation directly in waveform space via flow matching, while two concurrent TTS systems---WavTTS~\citep{chen2026wavtts} and BareWave~\citep{fan2026barewave}---apply non-autoregressive (NAR) Diffusion Transformers (DiTs~\citep{peebles2023dit}) directly to patched waveforms. WavTTS operates on fine 160-sample patches (100\,Hz) supervised by an un-gated 7-scale DAC~\citep{kumar2023dac} mel-spectrogram loss across the entire flow trajectory, whereas BareWave scales to 768-sample patches (31.25\,Hz at 24\,kHz) using full-trajectory representation alignment, a two-stage noise continuation schedule, and Velocity-Aware Perceptual Alignment (VAPA) over multi-resolution STFT distances. Despite narrowing the gap to latent TTS, both WavTTS and BareWave are trained from scratch as flat, single-resolution, fixed-duration NAR DiTs---structurally incompatible with causal multimodal joint training alongside text in decoder-only LLMs and lacking KV-caching or streaming emission. VOX pushes raw-waveform TTS beyond these constraints by scaling to compact \textbf{1,024-sample patches at 24\,kHz} (24\,Hz token rate) within a causal autoregressive language model with chunk-wise flow matching, dynamic stopping, a 24$\rightarrow$96\,Hz multi-resolution raw-waveform hierarchy, and complementary time-gated supervision (early-time REPA paired with late-time mel and speaker losses) in a single-stage schedule.

\section{VOX: Architecture and Methodology}
\label{sec:method}

\subsection{Problem Diagnosis: Three Walls of Large-Patch Raw-Waveform LMs}
\label{sec:diagnosis}

Extending chunk-wise autoregressive flow matching~\citep{liu2025dragonfm} directly into raw 24\,kHz waveform space at an aggressive \textbf{1,024-sample patch scale} (24\,Hz) immediately exposes three coupled failure modes that neither arise in two-stage codec models nor are fully resolved by flat, small-patch NAR waveform DiTs~\citep{chen2026wavtts,fan2026barewave}:
\begin{itemize}[leftmargin=1.5em]
\item \textbf{Wall 1 --- The Semantic--Phase Gap.} Unlike discrete codecs, continuous codec latents, or mel-spectrograms that abstract away raw waveform phase, aligning coarse subword text tokens to 1,024-sample (41.7\,ms) raw-waveform patches under causal chunk-AR packs multiple pitch periods and rapid transients into a single token; in raw Euclidean sample coordinates, flow-matching MSE is dominated by local waveform phase shifts rather than phonetic identity, impeding text--speech alignment and pronunciation convergence.
\item \textbf{Wall 2 --- The Frequency--Resolution Bottleneck.} Whereas vocoders offload high-frequency synthesis and prior raw-waveform DiTs rely on finer patches (160--768 samples), decoding 1,024 raw samples in one shot from a single flat 24\,Hz hidden state forces one representation to serve both long-range prosody and fine high-frequency harmonic detail, resulting in muffled fricatives, blurred transients, and patch-boundary artifacts.
\item \textbf{Wall 3 --- The Speaker--Context Entanglement.} Relying solely on a raw-waveform AR prompt prefix entangles global speaker timbre with local prompt acoustics (such as background noise) and suffers from attention decay and speaker drift across chunks; conversely, naively injecting global speaker conditioning or applying un-gated waveform speaker supervision competes with phonetic formation in the 24\,Hz backbone, degrading intelligibility.
\end{itemize}
VOX is designed as a minimal, unified architecture in which each component directly addresses one of these three walls.

\subsection{Large-Patch Chunk-AR Flow Matching in Raw Waveform Space}
\label{sec:chunk_ar}

\begin{figure}[t]
\centering
\includegraphics[width=1.0\textwidth]{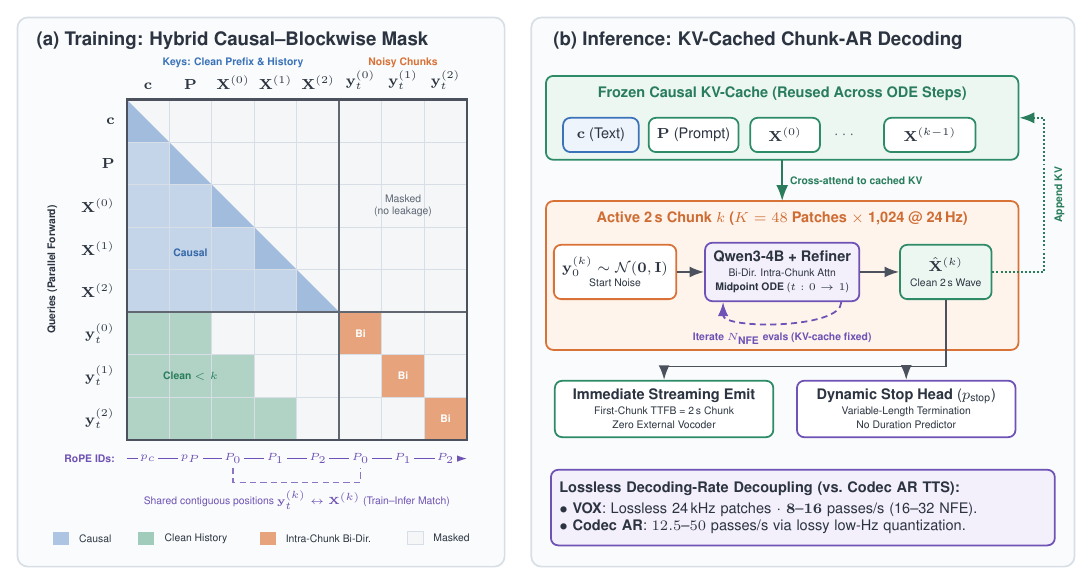}
\caption{\textbf{Hybrid Causal--Blockwise Attention and KV-Cached Chunk-AR Decoding.} \textbf{(a)~Training:} In a single parallel forward pass, text $\mathbf{c}$, prompt $\mathbf{P}$, and clean history $\mathbf{X}^{(0..2)}$ follow strict causal attention, while each noisy 2\,s chunk $\mathbf{y}_t^{(k)}$ attends only to clean history $\mathbf{X}^{(<k)}$ (preventing target leakage) and bidirectionally within itself (capturing local future prosody). Sharing contiguous RoPE position IDs between $\mathbf{y}_t^{(k)}$ and $\mathbf{X}^{(k)}$ guarantees exact train--inference alignment. \textbf{(b)~Inference:} The clean prefix is frozen in KV-cache while each active 2\,s chunk is denoised in $N_{\text{NFE}}$ batched-CFG function evaluations (e.g., 16 NFE = \textbf{8 LLM passes/sec}, or our default 16-step second-order Midpoint = 32 NFE = \textbf{16 LLM passes/sec}).}
\label{fig:attn_mask}
\end{figure}

Given text tokens $\mathbf{c} = (c_1, \dots, c_M)$, a reference speaker waveform $\mathbf{p}$, and a target waveform $\mathbf{x}$ at nominal 24\,kHz (exact $f_s = 24{,}576\text{\,Hz} = 24 \times 1{,}024\text{\,Hz}$ for integer power-of-two patch alignment across 24/96\,Hz), VOX partitions raw audio into non-overlapping \textbf{1,024-sample patches} (24\,Hz, $41.67$\,ms/patch):
\begin{equation}
\mathbf{X} = [\mathbf{x}_1, \dots, \mathbf{x}_T] \in \mathbb{R}^{T \times 1024}, \qquad \mathbf{P} = [\mathbf{p}_1, \dots, \mathbf{p}_{T_p}] \in \mathbb{R}^{T_p \times 1024}.
\end{equation}
Target patches are grouped into 2-second autoregressive chunks ($K = 48$ patches/chunk). For chunk $k$, VOX defines a linear conditional flow-matching path between Gaussian noise $\mathbf{z}^{(k)} \sim \mathcal{N}(\mathbf{0}, \mathbf{I})$ and $\mathbf{X}^{(k)}$:
\begin{equation}
\mathbf{y}_t^{(k)} = (1 - t)\,\mathbf{z}^{(k)} + t\,\mathbf{X}^{(k)}, \qquad \mathbf{v}^{\star(k)} = \mathbf{X}^{(k)} - \mathbf{z}^{(k)}, \qquad t \in [0, 1).
\label{eq:flow_path}
\end{equation}
Following the manifold $x$-prediction principle of pixel-space Transformers~\citep{li2025jit}, the network directly predicts the clean waveform chunk $\hat{\mathbf{X}}_1^{(k)} = f_\theta(\mathbf{y}_t^{(k)}, t \mid \mathbf{c}, \mathbf{P}, \mathbf{X}^{(<k)}, \mathbf{e}_{\text{spk}})$, recovering the instantaneous velocity via
\begin{equation}
\hat{\mathbf{v}}_t^{(k)} = \frac{\hat{\mathbf{X}}_1^{(k)} - \mathbf{y}_t^{(k)}}{\max(1 - t,\, \epsilon_{\min})},
\label{eq:x_to_v}
\end{equation}
where $\epsilon_{\min} > 0$ prevents numerical instability as $t \to 1$. Initialized from Qwen3-4B~\citep{yang2025qwen3}, VOX applies a \emph{hybrid causal-blockwise attention mask} (Figure~\ref{fig:attn_mask}): causal attention spans text, prompt, and clean history $\mathbf{X}^{(<k)}$ (enabling exact KV-cache reuse across chunks without recomputing history), while bidirectional attention operates within each noisy chunk $\mathbf{y}_t^{(k)}$. Per-sample padding masks and contiguous position IDs eliminate batched train--inference mismatch.

\paragraph{Dynamic Stop Head.}
To enable open-ended, variable-length generation without an external duration predictor, VOX attaches a lightweight binary linear stop head directly to the final LLM hidden state of each patch within chunk $k$:
\begin{equation}
p_{\text{stop}, j}^{(k)} = \sigma\!\big(\mathbf{w}_{\text{stop}}^\top \mathbf{h}_{\text{coarse}, j}^{(k)} + b_{\text{stop}}\big), \qquad j \in \{1, \dots, K\},
\label{eq:stop_head}
\end{equation}
supervised with binary cross-entropy ($\mathcal{L}_{\text{stop}}$) over conditioned (non-CFG-dropped) examples once phonetic alignment has stabilized. At inference, generation halts automatically once the predicted stop probability crosses threshold $\tau_{\text{stop}}$ within the active chunk, cleanly trimming trailing silence without pre-estimating utterance duration.

\paragraph{Sequence Efficiency and Effective Decoding Rate: Bridging Pure AR and NAR DiT.}
Pairing 1,024-sample patching with chunk-wise autoregression yields three structural efficiency advantages over both flat NAR DiTs and token-by-token discrete AR TTS:
\begin{itemize}[leftmargin=1.5em]
\item \textbf{Compact Inference Sequences and KV-Cache Footprint (vs.\ NAR Waveform DiTs).} Operating at 24\,Hz cuts per-utterance audio sequence length $L$ at inference by $4.17\times$ relative to 16\,kHz 160-sample patching (WavTTS, 100\,Hz) and $1.33\times$ relative to 24\,kHz 768-sample patching (BareWave, 31.25\,Hz), directly shrinking KV-cache memory and per-step attention cost (which attends only from the $K=48$ active tokens rather than full-utterance $O(L^2)$ self-attention on every ODE step). Although parallel chunk training concatenates clean history and noisy chunks ($\approx 2L$ target tokens, still $>2\times$ shorter than WavTTS), it enables single-pass teacher-forced supervision over all chunks simultaneously.
\item \textbf{Local Future Lookahead with Causal Streaming (vs.\ Pure AR and Pure DiT).} This lookahead is especially critical in raw waveform space, where no external vocoder exists to smooth phase across frame boundaries: unlike strictly left-to-right AR models that must irreversibly commit local waveform phase at each patch, intra-chunk bidirectional attention allows VOX to jointly resolve cross-patch phase continuity, coarticulation, and prosody across a 2-second window, while inter-chunk causality preserves streaming emission and dynamic length absent in full-utterance NAR DiTs.
\item \textbf{Lossless Decoding-Rate Decoupling (vs.\ Low-Hz Codec AR TTS).} To reduce the number of sequential memory-bandwidth-bound AR loops per second of speech, conventional token-by-token AR audio LMs must either engineer ultra-low-frame-rate discrete codecs (down to 5--12.5\,Hz RVQ/FSQ) or apply temporal patch compression prior to the main autoregressive decoder (e.g., MiMo-Audio~\citep{xiaomi2025mimoaudio}, which aggregates 25\,Hz RVQ tokens down to 6.25\,Hz)---both of which introduce \emph{irreversible lossy information bottlenecks} that discard fine phase and harmonics before language modeling. By contrast, VOX's 1,024-sample patching is a \textbf{100\% lossless, invertible bijection} preserving every 24\,kHz waveform sample intact; denoising a 2-second chunk in $N_{\text{NFE}}$ parallel ODE function evaluations (with batched CFG as a single forward pass) requires $N_{\text{NFE}} / 2$ sequential LLM forward passes per second of audio---\textbf{8 passes/sec at 16 NFE} and \textbf{16 passes/sec at 32 NFE} (default 16-step Midpoint)---flexibly tunable at inference time without retraining any tokenizer, and orthogonal to few-step distillation such as MeanFlow~\citep{geng2025meanflow} (down to 0.5--2.0 passes/sec at 1--4 NFE).
\end{itemize}

\subsection{Breaking Wall 1: Acoustic Grounding and Time-Gated Semantic Alignment}
\label{sec:repa}

To bridge the semantic--phase gap of 1,024-sample patches, VOX anchors both the input and internal representations of the autoregressive backbone:
\begin{itemize}[leftmargin=1.5em]
\item \textbf{Acoustic Grounding.} Inspired by representation grounding in PixelDiT2~\citep{yu2026pixeldit2}, VOX enriches raw 1,024-sample patch embeddings with residual features from a frozen pretrained waveform encoder via a lightweight time-conditioned projection, providing acoustic-semantic priors before the 24\,Hz backbone while keeping the generative target and output strictly in lossless 24\,kHz raw waveform space without any latent bottleneck or decoder.
\item \textbf{Time-Gated Semantic Alignment (REPA).} Following Representation Alignment~\citep{yu2024repa}, we align an intermediate LLM hidden state $\mathbf{h}_{\text{mid}}$ with frozen self-supervised features from the base WavLM-Large model~\citep{chen2022wavlm} (distinct from the SV-finetuned verifier used for SIM-O evaluation), temporally aligned via linear interpolation through a lightweight projection head $\psi$:
\begin{equation}
\mathcal{L}_{\text{REPA}} = \mathbb{E}_{t \le t_{\text{repa}}}\!\left[1 - \cos\!\big(\psi(\mathbf{h}_{\text{mid}}),\; \Phi_{\text{WavLM}}(\mathbf{x})\big)\right].
\label{eq:repa}
\end{equation}
Applied exclusively during training with zero inference overhead, gating $\mathcal{L}_{\text{REPA}}$ strictly to the early denoising regime ($t \le t_{\text{repa}}$) guides phonetic and lexical formation precisely when coarse articulation emerges, while leaving high-$t$ steps unconstrained to synthesize fine acoustic texture and clean pauses.
\end{itemize}

\subsection{Breaking Wall 2: Hierarchical Multi-Resolution Waveform Decoding}
\label{sec:hierarchy}

Mirroring frequency and dual-level decoupling in pixel-space diffusion~\citep{ma2025deco,yu2025pixeldit}, VOX resolves the 24\,Hz resolution bottleneck by progressively decoding waveforms across two temporal scales entirely in raw waveform coordinates:
\begin{enumerate}[leftmargin=1.5em]
\item \textbf{Semantic Backbone (24\,Hz LLM, 1,024 samples/token).} The Qwen3-4B backbone produces semantic-prosodic hidden states $\mathbf{h}_{\text{coarse}} \in \mathbb{R}^{K \times d}$ and a coarse waveform estimate $\hat{\mathbf{X}}_{\text{coarse}}$ governing global rhythm and lexical content.
\item \textbf{Harmonic Refiner (96\,Hz, 256 samples/token).} To reconstruct fine-grained harmonics, crisp upper-band fricatives, and sharp transients, we upsample $\mathbf{h}_{\text{coarse}}$ by $4\times$ to 96\,Hz and fuse it with the current noisy ODE state $\mathbf{y}_t$ (reshaped to $4K \times 256$) through a lightweight time-gated residual refiner conditioned on $t$ and $\mathbf{e}_{\text{spk}}$. The time-conditioned gate suppresses raw noise leakage from $\mathbf{y}_t$ at low $t$ while passing through fine-grained waveform phase at high $t$, directly yielding the final 24\,kHz raw waveform $\hat{\mathbf{X}}_{\text{final}} \in \mathbb{R}^{K \times 1024}$ without any external vocoder.
\end{enumerate}

\subsection{Breaking Wall 3: Decoupled Speaker Conditioning and Composite Objective}
\label{sec:spk}

To disentangle global speaker identity from local acoustic context and background noise while preserving intelligibility and acoustic fidelity, VOX separates the AR acoustic prefix from full-chain timbre supervision:
\begin{itemize}[leftmargin=1.5em]
\item \textbf{Decoupled Full-Chain Zero-Init Conditioning.} Decoupled from the truncated AR prompt prefix $\mathbf{P}$, a 256-d L2-normalized speaker embedding $\mathbf{e}_{\text{spk}}$ is extracted from the \emph{full, un-truncated} reference waveform by a frozen ECAPA-TDNN~\citep{desplanques2020ecapa} speaker encoder (kept strictly independent from the WavLM-Large evaluation verifier) and injected into both resolution stages via zero-initialized projections to prevent cross-chunk speaker drift without disrupting early training dynamics.
\item \textbf{Late-Time Speaker Supervision.} At high flow times, once the coarse waveform envelope has formed, we supervise cosine speaker similarity over active speech segments against the clean reference embedding:
\begin{equation}
\mathcal{L}_{\text{spk}} = \mathbb{E}_{t \ge t_{\text{spk}}}\!\left[1 - \cos\!\big(\Phi_{\text{spk}}(\hat{\mathbf{X}}_{\text{final}}),\; \mathbf{e}_{\text{spk}}\big)\right],
\label{eq:spk_loss}
\end{equation}
locking in speaker timbre without distorting early phonetic trajectories.
\end{itemize}

\paragraph{End-to-End Objective.}
VOX is optimized jointly with multi-stage flow-matching velocity MSE ($\mathcal{L}_{\text{FM}}$), $t$-gated multi-resolution mel reconstruction ($\mathcal{L}_{\text{mel}}$), time-gated semantic alignment ($\mathcal{L}_{\text{REPA}}$), stop-token binary cross-entropy ($\mathcal{L}_{\text{stop}}$), and late-time speaker similarity ($\mathcal{L}_{\text{spk}}$):
\begin{equation}
\mathcal{L}_{\text{FM}} = \sum_{s \in \{\text{coarse}, \text{final}\}} \alpha_s \, \big\|\hat{\mathbf{v}}_{t,s} - \mathbf{v}^\star\big\|_2^2, \qquad
\mathcal{L}_{\text{mel}} = \mathbb{E}_{t \ge t_{\text{mel}}}\!\Big[\big\|\mathrm{Mel}(\hat{\mathbf{X}}_{\text{final}}) - \mathrm{Mel}(\mathbf{X})\big\|_1\Big],
\label{eq:fm_mel}
\end{equation}
\begin{equation}
\mathcal{L} = \mathcal{L}_{\text{FM}} + \mathcal{L}_{\text{mel}} + \lambda_{\text{repa}}\mathcal{L}_{\text{REPA}} + \mathcal{L}_{\text{stop}} + \lambda_{\text{spk}}\mathcal{L}_{\text{spk}}.
\label{eq:total_loss}
\end{equation}

\paragraph{Comparison of Perceptual and Representation Losses with WavTTS and BareWave.}
VOX differs fundamentally from contemporary raw-waveform DiTs in how spectral supervision interacts with flow time $t$ and architecture. \textbf{WavTTS}~\citep{chen2026wavtts} applies an \emph{un-gated 7-scale DAC mel-spectrogram loss} (window lengths 32--2048, mel bins 5--320) uniformly across all $t$ on a flat 160-sample DiT without REPA or speaker supervision. \textbf{BareWave}~\citep{fan2026barewave} notes that sample-domain spectral losses mismatch velocity-space error scaling ($1/(1-t)^2$), and therefore introduces a two-stage training recipe (logit-normal pretraining followed by uniform continuation) combining un-gated REPA with \emph{Velocity-Aware Perceptual Alignment (VAPA)} over multi-resolution STFT distances. By contrast, \textbf{VOX} resolves the time--frequency tension in a \emph{single-stage} objective through hard complementary time gating and architectural hierarchy: (i) early-time WavLM REPA anchors coarse 24\,Hz phonetic trajectories without fighting high-frequency texture; (ii) our 24$\rightarrow$96\,Hz waveform decoder structurally shoulders fine-grained harmonic and high-frequency synthesis, allowing a lightweight \emph{late-time $t$-gated chunk mel loss} to polish spectral fidelity without distorting low-$t$ trajectories or requiring multi-stage continuation; and (iii) late-time speaker supervision $\mathcal{L}_{\text{spk}}$ explicitly locks in speaker timbre---a mechanism absent in both WavTTS and BareWave.

\subsection{Inference: Shifted Midpoint ODE and SWA}
\label{sec:inference}

At inference time, VOX synthesizes raw 24\,kHz audio chunk-by-chunk with KV-caching over clean history and automatic stop-head termination (Eq.~\eqref{eq:stop_head}). Within each 2-second chunk, we integrate the learned flow-matching ODE~\citep{lipman2022flow,liu2022flow} from $\mathbf{y}_0^{(k)} \sim \mathcal{N}(\mathbf{0}, \mathbf{I})$ to $t=1$ using a 16-step second-order \textbf{Midpoint solver} (2 function evaluations per step, i.e., \textbf{32 NFE} per 2\,s chunk, with conditional and unconditional CFG~\citep{ho2022cfg} branches batched into a single LLM forward pass) over a shifted power time grid that concentrates step resolution in the early phonetic-formation regime.

\paragraph{Stochastic Weight Averaging (SWA).}
Averaging neighboring training checkpoints in weight space~\citep{izmailov2018swa} smooths step-to-step SGD variance in high-dimensional raw-waveform flow matching at zero additional inference latency, consistently improving intelligibility (WER), speaker similarity, and naturalness.

\section{Experiments}
\label{sec:exp}

\subsection{Experimental Setup}

\paragraph{Training Data and Implementation Details.}
VOX is initialized from Qwen3-4B~\citep{yang2025qwen3} (36 layers) and trained on \textbf{100K hours of Emilia speech}~\citep{he2024emilia} (matching the standard training scale of F5-TTS, E2-TTS, and WavTTS; resampled to $24{,}576$\,Hz with active-speech RMS normalization). We apply early-time WavLM REPA at LLM Layer~12 ($\lambda_{\text{repa}}=0.05$), weight $\mathcal{L}_{\text{spk}}$ at $\lambda_{\text{spk}}=0.14$, and restrict stop loss to conditioned samples. Training uses AdamW ($\beta_1=0.9, \beta_2=0.95$) under FSDP on 8$\times$ A100 GPUs with gradient clipping. At inference, $\mathbf{e}_{\text{spk}}$ is extracted from the full clean reference waveform, each 2\,s chunk is decoded with the default 16-step second-order Midpoint solver (32 NFE), and SWA averages checkpoints across 120k--140k steps.

\paragraph{Benchmark and Metrics.}
We evaluate zero-shot TTS on two standard public English benchmarks: \textbf{\texttt{Seed-TTS-Eval} (EN)}~\citep{anastassiou2024seedtts} and \textbf{\texttt{LibriSpeech-PC test-clean}}~\citep{panayotov2015librispeech,meister2023librispeechpc,fan2026barewave}. Following official protocols, we report Word Error Rate (\textbf{WER, \%}) transcribed by \texttt{Whisper-large-v3}~\citep{radford2023whisper}, cosine speaker similarity (\textbf{SIM-O}) computed against the original reference prompt using a speaker-verification-finetuned \texttt{WavLM-Large}~\citep{chen2022wavlm}, and predicted naturalness (\textbf{UTMOS}~\citep{saeki2022utmos}).

\subsection{Main Results on \texttt{Seed-TTS-Eval} (EN) and \texttt{LibriSpeech-PC}}

Table~\ref{tab:seed_tts_full} places VOX within the broader \texttt{Seed-TTS test-en} benchmark landscape reported by~\citet{chen2026wavtts} and~\citet{fan2026barewave}, spanning autoregressive codec models, non-autoregressive latent/mel models, non-autoregressive raw-waveform models (WavTTS and BareWave), and our new \textbf{AR Waveform Space} paradigm (VOX), trained on the standard 100K-hour Emilia corpus. Operating directly on 1,024-sample 24\,kHz raw waveform patches without any neural vocoder, \textbf{VOX (+SWA, Default 32 NFE)} achieves \textbf{2.59\% WER}, \textbf{0.66 SIM-O}, and \textbf{3.89 UTMOS} (improving over VOX Base at 2.92\% / 0.65 / 3.88), and scales further to \textbf{2.57\% WER}, \textbf{0.67 SIM-O}, and \textbf{3.90 UTMOS} at 48 NFE. Among autoregressive models, VOX surpasses CosyVoice (4.29\%) and Llasa-1B (3.22\%) and matches CosyVoice~2 (2.57\%) in WER while surpassing all of them in speaker similarity (0.66--0.67 vs.\ 0.57--0.65). Against contemporary raw-waveform NAR DiTs, VOX outperforms BareWave by \textbf{+0.06--0.07 SIM-O} (0.66--0.67 vs.\ 0.60) and \textbf{+0.17--0.18 UTMOS} (3.89--3.90 vs.\ 3.72), surpasses WavTTS (0.65) in speaker similarity, and trails WavTTS (3.92) by only 0.02--0.03 in UTMOS while synthesizing 24\,kHz full-band audio (versus 16\,kHz in WavTTS) and surpassing F5-TTS (3.73), ZipVoice (3.83), and LongCat-AudioDiT (3.80).

\paragraph{Generalization to \texttt{LibriSpeech-PC} and Role of the 4B Pretrained LLM Backbone.}
Table~\ref{tab:librispeech_pc} evaluates cross-benchmark generalization on \texttt{LibriSpeech-PC test-clean}: \textbf{VOX (+SWA)} achieves \textbf{3.09\% WER}, \textbf{0.648 SIM-O}, and \textbf{3.96 UTMOS}, achieving the second-highest speaker similarity across all compared systems---outperforming E2-TTS Base (0.632), BareWave (0.614), and F5-TTS Base (0.597)---while also outperforming F5-TTS Base (3.17\%) and E2-TTS Base (4.32\%) in WER without any external vocoder. Notably, VOX's 4B parameter count is not introduced to inflate capacity for short-utterance TTS, but is inherited directly from an off-the-shelf pretrained text LLM (Qwen3-4B) to establish drop-in compatibility with general-purpose language models. In a controlled comparison on \texttt{Seed-TTS-Eval} (EN) using the exact same architecture, initializing from pretrained Qwen3-4B cuts WER from 4.45\% (random initialization, 0.57 SIM-O) to \textbf{2.92\%} (0.65 SIM-O; and \textbf{2.59\%} / 0.66 with SWA at default 32 NFE), confirming that pretrained linguistic representations substantially accelerate raw-waveform convergence while natively unlocking KV-cached chunk-AR streaming and tunable decoding rates (Section~\ref{sec:chunk_ar} and Table~\ref{tab:nfe_scaling}).

\begin{table}[t]
\centering
\setlength{\tabcolsep}{7pt}
\renewcommand{\arraystretch}{1.2}
\resizebox{\textwidth}{!}{%
\begin{tabular}{lccccc}
\toprule
\multirow{2}{*}{\textbf{Model}} & \multirow{2}{*}{\textbf{Params}} & \multirow{2}{*}{\textbf{Data (hrs)}} & \multicolumn{3}{c}{\textbf{Seed-TTS test-en}} \\
\cmidrule(lr){4-6}
 & & & \textbf{WER (\%)$\downarrow$} & \textbf{SIM-O$\uparrow$} & \textbf{UTMOS$\uparrow$} \\
\midrule
Ground Truth & -- & -- & 1.79 & 0.73 & 3.53 \\
\midrule
\multicolumn{6}{l}{\textbf{AR Models$^\dagger$}} \\
CosyVoice~\citep{du2024cosyvoice} & 416M & 170K Multi. & 4.29 & 0.61 & -- \\
CosyVoice 2~\citep{du2024cosyvoice2} & 618M & 167K Multi. & 2.57 & 0.65 & -- \\
Llasa-1B~\citep{ye2025llasa} & 1370M & 250K Multi. & 3.22 & 0.57 & -- \\
Spark-TTS~\citep{wang2025sparktts} & 507M & 102K Multi. & 1.98 & 0.58 & -- \\
\midrule
\multicolumn{6}{l}{\textbf{NAR Latent/Mel-Spectrogram Models}} \\
MaskGCT~\citep{wang2025maskgct} & 1048M & 100K Emilia & 2.36 & \underline{0.71} & 3.57 \\
E2-TTS~\citep{eskimez2024e2} & 333M & 100K Emilia & 2.21 & \underline{0.71} & 3.20 \\
F5-TTS~\citep{chen2024f5} & 336M & 100K Emilia & 1.65 & 0.66 & 3.73 \\
ZipVoice~\citep{zhu2025zipvoice} & 123M & 100K Emilia & \underline{1.60} & 0.70 & 3.83 \\
LongCat-AudioDiT~\citep{xin2026longcat} & 1420M & 100K Multi. & 1.94 & \textbf{0.76} & 3.80 \\
\midrule
\multicolumn{6}{l}{\textbf{NAR Waveform Space Models}} \\
BareWave~\citep{fan2026barewave} & 984M & 19.4K EN & 1.75 & 0.60 & 3.72 \\
WavTTS~\citep{chen2026wavtts} & 673M & 100K Emilia & \textbf{1.50} & 0.65 & \textbf{3.92} \\
\midrule
\multicolumn{6}{l}{\textbf{AR Waveform Space Models (Ours, 1,024-Sample Patch @ 24\,kHz)}} \\
\textbf{VOX (Base, 32 NFE)} & 4B & 100K Emilia & 2.92 & 0.65 & 3.88 \\
\textbf{VOX (+SWA, 32 NFE Default)} & 4B & 100K Emilia & 2.59 & 0.66 & 3.89 \\
\textbf{VOX (+SWA, 48 NFE)} & 4B & 100K Emilia & 2.57 & 0.67 & \underline{3.90} \\
\bottomrule
\end{tabular}}
\vspace{6pt}
\caption{Zero-shot TTS comparison on the \texttt{Seed-TTS test-en} benchmark. Baseline figures are adapted from~\citet{chen2026wavtts} and~\citet{fan2026barewave} ($^\dagger$results reported in original papers; ``Multi.'' denotes multilingual training data). Best overall results are in \textbf{bold} and second-best are \underline{underlined}. Trained on 100K Emilia, VOX introduces the first \textbf{AR Waveform Space} category using a pretrained 4B LLM with 1,024-sample 24\,kHz patches.}
\label{tab:seed_tts_full}
\end{table}

\begin{table}[t]
\centering
\setlength{\tabcolsep}{7pt}
\renewcommand{\arraystretch}{1.2}
\resizebox{\textwidth}{!}{%
\begin{tabular}{lccccc}
\toprule
\multirow{2}{*}{\textbf{Model}} & \multirow{2}{*}{\textbf{Params}} & \multirow{2}{*}{\textbf{Data (hrs)}} & \multicolumn{3}{c}{\textbf{LibriSpeech-PC test-clean}} \\
\cmidrule(lr){4-6}
 & & & \textbf{WER (\%)$\downarrow$} & \textbf{SIM-O$\uparrow$} & \textbf{UTMOS$\uparrow$} \\
\midrule
Ground Truth & -- & -- & 2.48 & 0.695 & 4.10 \\
\midrule
\multicolumn{6}{l}{\textbf{Intermediate-Representation Baselines}} \\
CosyVoice 2~\citep{du2024cosyvoice2} & 618M & 167K Multi. & \textbf{2.05} & \textbf{0.659} & \textbf{4.38} \\
FireRedTTS~\citep{guo2024fireredtts}$^\dagger$ & $\sim$580M & 248K Multi. & \underline{2.69} & 0.470 & -- \\
F5-TTS Base (+Vocos~\citep{siuzdak2024vocos})~\citep{chen2024f5} & 336M+14M & 19.4K EN & 3.17 & 0.597 & \underline{4.10} \\
E2-TTS Base (+Vocos~\citep{siuzdak2024vocos})~\citep{eskimez2024e2} & 333M+14M & 19.4K EN & 4.32 & 0.632 & 3.84 \\
\midrule
\multicolumn{6}{l}{\textbf{NAR Waveform Space Models}} \\
BareWave~\citep{fan2026barewave} & 984M & 19.4K EN & 2.88 & 0.614 & 4.01 \\
\midrule
\multicolumn{6}{l}{\textbf{AR Waveform Space Models (Ours, 1,024-Sample Patch @ 24\,kHz)}} \\
\textbf{VOX (+SWA, 32 NFE)} & 4B & 100K Emilia & 3.09 & \underline{0.648} & 3.96 \\
\bottomrule
\end{tabular}}
\vspace{6pt}
\caption{Zero-shot TTS comparison on \texttt{LibriSpeech-PC test-clean}. Baseline results are adapted from~\citet{fan2026barewave} ($^\dagger$prior reported results). Best overall results are in \textbf{bold} and second-best are \underline{underlined}.}
\label{tab:librispeech_pc}
\end{table}

\subsection{Ablation Studies and Architectural Analysis}
\label{sec:ablation}

\paragraph{Orthogonality of Multi-Resolution Waveform Refinement, Speaker Conditioning, and REPA Depth.}
To verify why large-patch raw-waveform language modeling requires both multi-resolution waveform refinement (96\,Hz) and decoupled full-chain speaker injection, Table~\ref{tab:arch_ablation} reports controlled ablations on \texttt{Seed-TTS-Eval} (EN). Enabling multi-resolution waveform refinement alone achieves 3.52\% WER but leaves SIM-O at 0.56. Conversely, adding global speaker conditioning to the LLM without multi-resolution raw-state refinement yields 3.25\% WER and lifts SIM-O to 0.61, still leaving a clear gap on both intelligibility and timbre. Unifying both via zero-initialized full-chain injection (Semantic Backbone + Harmonic Refiner) with clean prompt targeting and late-time $\mathcal{L}_{\text{spk}}$ simultaneously achieves high intelligibility (2.92\% WER) and strong zero-shot speaker similarity (0.65 SIM-O). In parallel, Table~\ref{tab:repa_layer} evaluates attaching early-time $t$-gated WavLM REPA across shallow (Layer~8), one-third depth (Layer~12, default), and deep (Layer~24) blocks of the 36-layer Qwen3-4B backbone, showing that one-third depth (Layer~12, 2.92\% WER / 0.650 SIM-O) outperforms both shallower (3.21\% WER) and deeper (2.96\% WER / 0.634 SIM-O) attachment.

\begin{table}[t]
\centering
\begin{minipage}[t]{0.55\textwidth}
\centering
\setlength{\tabcolsep}{4pt}
\renewcommand{\arraystretch}{1.22}
\resizebox{\textwidth}{!}{%
\begin{tabular}{lcccc}
\toprule
\textbf{Architecture Variant} & \textbf{Multi-Res.} & \textbf{Spk Cond.} & \textbf{WER$\downarrow$} & \textbf{SIM-O$\uparrow$} \\
\midrule
Spk-Only (no Refiner) & $\times$ & \checkmark (LLM) & 3.25 & 0.61 \\
Multi-Res.-Only & \checkmark & $\times$ & 3.52 & 0.56 \\
\textbf{VOX Joint (Full-Chain)} & \checkmark & \checkmark (Both) & \textbf{2.92} & \textbf{0.65} \\
\bottomrule
\end{tabular}}
\vspace{4pt}
\caption{Orthogonality ablation of multi-resolution refinement (96\,Hz) and full-chain zero-init speaker conditioning.}
\label{tab:arch_ablation}
\end{minipage}
\hfill
\begin{minipage}[t]{0.42\textwidth}
\centering
\setlength{\tabcolsep}{5pt}
\renewcommand{\arraystretch}{1.22}
\resizebox{\textwidth}{!}{%
\begin{tabular}{lcc}
\toprule
\textbf{REPA Layer (Qwen3-4B)} & \textbf{WER$\downarrow$} & \textbf{SIM-O$\uparrow$} \\
\midrule
Layer 8 ($22\%$ depth) & 3.21 & 0.645 \\
\textbf{Layer 12 (Default, $33\%$)} & \textbf{2.92} & \textbf{0.650} \\
Layer 24 ($67\%$ depth) & 2.96 & 0.634 \\
\bottomrule
\end{tabular}}
\vspace{4pt}
\caption{WavLM REPA depth ablation across 36 LLM layers.}
\label{tab:repa_layer}
\end{minipage}
\end{table}

\paragraph{Decoupled Clean Prompt Embedding and Time-Grid Invariants.}
Decoupling the global speaker embedding input (using the full, clean reference waveform) from the truncated AR waveform prefix yields an immediate \textbf{+0.026 SIM-O} gain without hurting intelligibility. Furthermore, consistent with raw-space flow-matching theory~\citep{li2025jit} and our early-time REPA gating, allocating sufficient ODE discretization budget to the earliest phonetic-formation regime (via shifted time schedules) and preserving the exact $\mathcal{N}(\mathbf{0}, \mathbf{I})$ prior are essential: in controlled diagnostic sweeps, shifting ODE discretization budget away from low $t$ increases relative WER by over 50\%.

\paragraph{Flow-Time Decoupling, Loss Design, Parameterization, and Acoustic Grounding.}
To systematically validate each component of VOX's single-stage training recipe against internal alternatives, Table~\ref{tab:loss_ablation} isolates: (i) $x$-prediction versus $v$-prediction (verifying the raw-waveform manifold hypothesis~\citep{li2025jit}); (ii) Acoustic Grounding versus bare linear patch projection; (iii) early-time WavLM REPA versus removing REPA or applying it uniformly across all $t \in [0,1]$; and (iv) late-time $t$-gated chunk mel loss versus un-gated full-$t$ mel supervision. Notably, replacing Acoustic Grounding with a bare linear patch projection degrades WER ($2.92\% \rightarrow 3.10\%$), SIM-O ($0.65 \rightarrow 0.62$), and UTMOS ($3.88 \rightarrow 3.81$), confirming the value of pretrained input-side waveform priors. Furthermore, removing complementary flow-time gating degrades not only WER and UTMOS, but also raises the silence floor (1st-percentile 20\,ms frame RMS) by 18--20\,dB ($-68.4 \rightarrow -48.4/-50.1$\,dBFS): enforcing WavLM semantic alignment at high $t$ conflicts with zero-amplitude pause suppression (as self-supervised features are largely invariant to low-level silence energy), while applying L1 mel supervision at low $t$ smears early Gaussian noise into unvoiced intervals.

\begin{table}[t]
\centering
\setlength{\tabcolsep}{6pt}
\renewcommand{\arraystretch}{1.22}
\resizebox{\textwidth}{!}{%
\begin{tabular}{lcccc}
\toprule
\textbf{VOX Training / Objective Variant} & \textbf{WER (\%)$\downarrow$} & \textbf{SIM-O$\uparrow$} & \textbf{UTMOS$\uparrow$} & \textbf{Silence Floor (dBFS)$\downarrow$} \\
\midrule
\textbf{VOX (Full, Base)} & \textbf{2.92} & \textbf{0.65} & \textbf{3.88} & \textbf{$-68.4$} \\
\midrule
\multicolumn{5}{l}{\emph{Parameterization \& Frontend (Wall 1)}} \\
\quad $v$-prediction (instead of $x$-prediction) & 12.92 & 0.15 & 2.00 & $-44.2$ \\
\quad w/o Acoustic Grounding (Linear Patch Proj.) & 3.10 & 0.62 & 3.81 & $-64.4$ \\
\midrule
\multicolumn{5}{l}{\emph{Flow-Time Supervision Decoupling (Walls 1--2)}} \\
\quad w/o WavLM REPA ($\lambda_{\text{repa}} = 0$) & 3.50 & 0.56 & 3.72 & $-51.4$ \\
\quad Full-$t$ WavLM REPA ($t \in [0,1]$, un-gated) & 3.70 & 0.61 & 3.69 & $-48.4$ \\
\quad Full-$t$ Chunk Mel Loss ($t \in [0,1]$, un-gated) & 3.80 & 0.60 & 3.71 & $-50.1$ \\
\bottomrule
\end{tabular}}
\vspace{6pt}
\caption{Controlled ablation of flow parameterization ($x$- vs.\ $v$-prediction), Acoustic Grounding, and complementary flow-time gating (early-time REPA vs.\ late-time Mel) within VOX on \texttt{Seed-TTS-Eval} (EN).}
\label{tab:loss_ablation}
\end{table}

\paragraph{Lossless Decoding-Rate Scaling (NFE vs.\ Effective Sequential AR Rate).}
A unique advantage of VOX's lossless chunk-AR formulation is that the effective sequential LLM decoding rate ($N_{\text{NFE}} / 2$ batched-CFG passes per second of audio for 2\,s chunks) can be tuned smoothly at inference time on the \emph{exact same checkpoint} without retraining any tokenizer. Table~\ref{tab:nfe_scaling} sweeps $N_{\text{NFE}} \in \{8, 16, 24, 32, 48\}$ per 2\,s chunk (spanning 4.0 to 24.0 sequential LLM passes per second) and quantifies the speed--quality trade-off across WER, SIM-O, UTMOS, RTF, and first-chunk TTFB. Note that all latency numbers are intentionally reported in \emph{unoptimized pure-Python PyTorch eager mode} on a single NVIDIA A100 80GB PCIe GPU (batch size 1, without \texttt{torch.compile}, CUDA Graphs, TensorRT-LLM/vLLM, or FP8/INT8 quantization), which introduces substantial Python dispatch and memory-bandwidth overhead; even in this unoptimized baseline, 16 NFE (8.0\,Hz) already achieves real-time streaming ($\text{RTF}=0.912$, 2.97\% WER), and standard inference compilation or few-step distillation (e.g., MeanFlow~\citep{geng2025meanflow}) can further compress both RTF and TTFB substantially.

\begin{table}[t]
\centering
\setlength{\tabcolsep}{6pt}
\renewcommand{\arraystretch}{1.22}
\resizebox{\textwidth}{!}{%
\begin{tabular}{ccccccc}
\toprule
\textbf{NFE / 2\,s Chunk} & \textbf{Eff.\ AR Rate (passes/s)} & \textbf{WER (\%)$\downarrow$} & \textbf{SIM-O$\uparrow$} & \textbf{UTMOS$\uparrow$} & \textbf{RTF$\downarrow$} & \textbf{TTFB (ms)$\downarrow$} \\
\midrule
8 & 4.0\,Hz & 5.63 & 0.647 & 3.72 & \textbf{0.575} & \textbf{1,561} \\
16 & 8.0\,Hz & 2.97 & 0.645 & 3.79 & 0.912 & 2,164 \\
24 & 12.0\,Hz & 2.75 & 0.652 & 3.85 & 1.238 & 2,819 \\
\textbf{32 (Default)} & \textbf{16.0\,Hz} & 2.59 & 0.658 & 3.89 & 1.593 & 3,429 \\
48 & 24.0\,Hz & \textbf{2.57} & \textbf{0.668} & \textbf{3.90} & 2.263 & 4,683 \\
\bottomrule
\end{tabular}}
\vspace{6pt}
\caption{Lossless decoding-rate trade-off of VOX (+SWA) on \texttt{Seed-TTS-Eval} (EN) using the second-order Midpoint solver (batched CFG, 2 NFE per Midpoint step). RTF and first-chunk TTFB are measured in unoptimized pure-Python PyTorch eager mode (batch size 1, no \texttt{torch.compile}/CUDA Graphs/quantization) on a single NVIDIA A100 80GB PCIe GPU over 20 multi-chunk utterances (mean duration 9.7\,s). At 16 NFE (8.0\,Hz), the 4B raw-waveform LLM achieves real-time streaming ($\text{RTF}=0.912$) with 2.97\% WER.}
\label{tab:nfe_scaling}
\end{table}

\paragraph{Stage-Wise Multi-Resolution Waveform Diagnostics.}
To inspect how VOX's dual-resolution hierarchy (24\,Hz $\rightarrow$ 96\,Hz) progressively reconstructs acoustic detail in raw waveform coordinates, we extract both the coarse prediction $\hat{\mathbf{X}}_{\text{coarse}}$ and refined output $\hat{\mathbf{X}}_{\text{final}}$ from the same trained VOX checkpoint. Table~\ref{tab:stage_diag} quantifies high-frequency energy ratio (4--12\,kHz), silence floor (1st-percentile 20\,ms frame RMS in dBFS), and relative inter-chunk boundary log-spectral jump ($\Delta\text{LSD} = \text{LSD}_{\text{seam}} - \text{LSD}_{\text{interior}}$; values $\le 0$ indicate seamless continuity indistinguishable from interior phoneme transitions), confirming consistent harmonic enrichment, silence suppression, and seamless 2.0\,s chunk-boundary continuity.

\begin{table}[!htbp]
\centering
\setlength{\tabcolsep}{8pt}
\renewcommand{\arraystretch}{1.22}
\resizebox{0.92\textwidth}{!}{%
\begin{tabular}{lccc}
\toprule
\textbf{VOX Decoding Stage Output} & \textbf{4--12\,kHz Ratio$\uparrow$} & \textbf{Silence Floor (dBFS)$\downarrow$} & \textbf{Boundary $\Delta$LSD (dB)$\le 0$} \\
\midrule
Stage 1: Semantic Backbone (24\,Hz, 1,024-pt) & 4.66\% & $-64.8$ & $-0.15$ \\
\textbf{Stage 2: Harmonic Refiner (96\,Hz, 256-pt)} & \textbf{5.10\%} & \textbf{$-68.4$} & \textbf{$-0.79$} \\
\bottomrule
\end{tabular}}
\vspace{6pt}
\caption{Stage-wise raw-waveform diagnostics across VOX's 24\,Hz $\rightarrow$ 96\,Hz hierarchy extracted from the same trained checkpoint (acoustic diagnostics evaluated on 100 randomly sampled multi-chunk utterances; $\Delta\text{LSD} = \text{LSD}_{\text{seam}} - \text{LSD}_{\text{interior}} \le 0$ confirms zero spectral discontinuity at 2.0\,s chunk seams).}
\label{tab:stage_diag}
\end{table}

\section{Limitations and Broader Impact}
\label{sec:limitations}

\paragraph{Limitations.}
Although VOX removes discrete audio tokenizers and standalone vocoders, iterative ODE denoising per 2-second chunk remains slower than single-pass models; accelerating VOX to 1--4 NFE via consistency models or MeanFlow~\citep{geng2025meanflow} (pushing the effective AR loop rate down to 0.5--2.0 passes/sec) remains an important engineering and modeling challenge. Moreover, our current empirical evaluation focuses on English zero-shot TTS at a fixed 2-second chunk granularity.

\paragraph{Broader Impact.}
High-fidelity zero-shot speech synthesis poses risks of unauthorized voice cloning and audio impersonation. Responsible deployment of VOX requires explicit speaker consent, imperceptible audio watermarking, and synthetic speech detection.

\section{Future Work}
\label{sec:future_work}

VOX establishes a clean foundation for autoregressive raw-waveform language modeling and opens several compelling research directions:
\begin{itemize}[leftmargin=1.5em]
\item \textbf{Multilingual and Cross-Lingual Zero-Shot TTS.} Scaling VOX beyond English to diverse languages and cross-lingual voice cloning is a natural next step. Because VOX operates directly over raw waveforms on a multilingual LLM backbone without language-specific phoneme frontends or discrete acoustic vocabularies, it can natively model tonal, rhythmic, and phonetic diversity across languages in a single unified model.
\item \textbf{Chunk Duration and Patch-Granularity Trade-Offs (500\,ms, 1\,s, 3\,s).} While this work adopts 2-second chunks (48 patches $\times$ 1,024 samples), systematically benchmarking shorter chunks (e.g., 500\,ms and 1\,s) against longer chunks (e.g., 3\,s)---as well as varying patch sizes---will clarify the fundamental Pareto frontier between first-chunk streaming latency (TTFB), intra-chunk bidirectional prosodic lookahead, and long-horizon stability.
\item \textbf{Unified Multimodal and Multi-Task Audio Generation.} Because VOX uses a standard causal decoder-only Transformer architecture, raw continuous waveform chunks can be natively interleaved and jointly trained alongside text and other modalities in unified Omni-LLMs. Extending this tokenizer-free raw-waveform paradigm to multi-task audio generation---spanning expressive style control, speech editing, speaker/voice generation, and general sound synthesis---represents an exciting path toward truly end-to-end multimodal foundation models.
\end{itemize}

\section{Conclusion}
\label{sec:conclusion}

We presented \textbf{VOX}, demonstrating that a pretrained large language model can speak directly in raw 24\,kHz waveforms---without discrete audio vocabularies, external duration predictors, or standalone neural vocoders. Bridging the raw-space renaissance in pixel-level image generation~\citep{chen2025pixelflow,li2025jit} with autoregressive language modeling, VOX unifies chunk-wise causal $x$-prediction flow matching on Qwen3-4B, a 24\,Hz$\rightarrow$96\,Hz multi-resolution waveform decoder, $t$-gated WavLM REPA, and decoupled speaker conditioning with late-time speaker supervision. Trained on 100K Emilia and achieving \textbf{2.59\% WER}, \textbf{0.66 SIM-O}, and \textbf{3.89 UTMOS} on full \texttt{Seed-TTS-Eval} (EN) and \textbf{3.09\% WER}, \textbf{0.648 SIM-O}, and \textbf{3.96 UTMOS} on \texttt{LibriSpeech-PC test-clean} at default 32 NFE, VOX opens a direct path toward unified, tokenizer-free multimodal language models in which raw continuous audio can be natively interleaved and jointly trained alongside text and other modalities within a single causal autoregressive architecture.


\FloatBarrier

\bibliography{mybib}
\bibliographystyle{plainnat}



\end{document}